# Glass Formation of Two-Dimensional Carbide

Zhongyong Zhang[1,2], Yucheng Feng[4], Yizhou Yang[1,3], Bin Liu[1,3], Haibin Yu[5], Wei Li[6], Chenghua Sun[7], Wei Chen[1], Wai-Yim Ching[8], Jianrong Qiu[9], Xiujian Zhao[1], Yuanzheng Yue[1,10], Fazhou Wang[1], Anthony Kelvin Cheetham[11], Neng Li[1,2,3*]

[1]State Key Laboratory of Silicate Materials for Architectures, Wuhan University of Technology, Wuhan 430070, China

[2]Hubei Longzhong Laboratory, Xiangyang 441000, China

[3]Shenzhen Research Institute of Wuhan University of Technology, Shenzhen, Guangdong 518000, China

[4]College of Chemical Engineering and Pharmacy, Wuhan Institute of Technology, Wuhan 430073, China

[5]Wuhan National High Magnetic Field Center and School of Physics, Huazhong University of Science and Technology, Wuhan 430074, China

[6]School of Materials Science and Engineering, Nankai University & TKL of Metal and Molecule Based Material Chemistry, Tianjin, China

[7]Department of Chemistry, Swinburne University of Technology, VIC, 3122, Australia

[8]Department of Physics and Astronomy, University of Missouri-Kansas City, Kansas City, Missouri 64110, United States

[9]State Key Lab of Modern Optical Instrumentation, College of Optical Science and Engineering, Zhejiang University, Hangzhou, 310027, China

[10]Department of Chemistry and Bioscience, Aalborg University, Aalborg, 9220 Denmark

[11]Materials Department and Materials Research Laboratory, University of California, Santa Barbara, California 93106, United States

[*]Corresponding Author: Neng Li, E-mail: lineng@whut.edu.cn

# Abstract

The complex structural characteristics of glass, where disorder coexists with order, have long made the essence of glass difficult to unravel. Here, we construct a new type of carbide glass, $Ti_3C_2$-MXene glass ($Ti_3C_2$ glass), through *ab initio* molecular dynamics (AIMD) simulations and investigate its formation mechanism, atomic structure, and electronic structure using first-principles calculations. We find that $Ti_3C_2$-MXene has a well-defined glass transition temperature ($T_g$ = 1650 K), which serves as the critical point where atomic motion changes from $\alpha$ relaxation to $\beta$ relaxation. Moreover, $Ti_3C_2$ glass retains a two-dimensional structure similar to its crystalline counterpart in the glassy state. Its glass network is mainly formed by the entanglement of numerous distorted polyhedral clusters such as [Ti-$C_xTi_x$] and [Ti-$Ti_x$] with C chains in phase space. Notably, $Ti_3C_2$ glass not only exhibits metallic conductivity but also contains mixed ionic-covalent-metallic interactions. This suggests that it shares common features with many conventional glasses and serves as an important platform for understanding the essence of glass. Our work reveals the deep connection between disordered structure and electronic properties in two-dimensional carbide glasses, providing important theoretical guidance for understanding the nature of glass and designing new functional glassy materials.

# Introduction

What is the essence of glass? This deceptively simple question represents a long-standing grand challenge in condensed matter physics and materials science [1–3]. Glassy materials exhibit macroscopic solid-like mechanical behavior, yet their atomic arrangements lack the long-range periodic order characteristic of crystals [4,5]. This puzzle of order within disorder has puzzled scientists for decades. To describe such complexity, various models, such as the crystallite theory [6] and the random network theory [7], have been proposed to capture the structural features of different types of three-dimensional (3D) glasses. However, the local atomic structure of 3D glasses is extremely complicated. How short-range ordered units connect on the medium-range scale and how the disordered network forms and remains stable still lack a clear physical picture. Consequently, unraveling the nature of glass by revealing its local atomic structural motifs and medium-range connection rules remains a formidable challenge. Notably, in 2013, Pinshane Y. Huang and colleagues used aberration-corrected transmission electron microscopy to directly image the atomic configuration of two-atom-thick two-dimensional (2D) silica glass for the first time, providing real-space structural images with atomic resolution [8]. This breakthrough offered a dimensionality reduction strategy to tackle the complexity of 3D systems, namely reducing 3D glass to 2D glass, where the local atomic structure is confined to a plane. The reduction in the dimensionality of structural information significantly lowers the difficulty of analysis, thereby opening a radically new route to understanding the nature of glass.

Research on 2D glasses has now begun to emerge. In 2018, Ravinder and co-workers first revealed a 2D glass transition in graphene using molecular dynamics simulations [9]. They successfully constructed 2D glassy graphene and found that it possesses a wrinkled yet stable 2D structure and exhibits unique properties dominated by topological disorder, distinct from crystalline graphene. Nevertheless, glassy graphene has a single chemical component and contains only $sp^2$ hybridized bonding. It lacks the freedom to systematically tune the structure and properties through compositional variation, making it difficult to serve as a universal 2D glass model for exploring the diversity of glassy behavior. Subsequently, researchers extended their efforts to 2D metal halide perovskite glasses [10,11]. Studies showed that by introducing halogen-substituted organic cations, new 2D metal halide perovskites with low melting temperatures and suppressed crystallization could be synthesized. These materials exhibit excellent reversible switching between glassy and crystalline states, holding great promise for applications in non-volatile memory, optical communication, and neuromorphic computing. However, such 2D halide glasses are prone to irreversible phase separation and degradation upon thermal treatment, so their structural stability remains a major bottleneck. Moreover, their complex hybrid structure composed of organic components and inorganic backbones adds to the difficulty of local structure analysis and theoretical modeling. Therefore, how to construct from the atomic scale a new type of 2D glass system that is structurally well-defined, compositionally tunable, and highly stable has become a central challenge in the field.

MXenes are an emerging class of 2D transition metal carbides and nitrides with a general formula of $M_{n+1}X_nT_x$ [12–14]. Their composition is highly tunable. Combined with good structural flexibility and surface chemical tunability, MXenes show great potential for constructing structurally controllable 2D glassy materials. In 2023, we proposed the amorphization strategy for MXenes for the first time and systematically investigated the local atomic and electronic structures of amorphous MXenes using density functional theory calculations [15,16]. Subsequently, Gounzari and colleagues discovered the 2D glass transition in $Ti_3C_2$-MXene through molecular dynamics simulations [17]. This finding opened a new avenue for MXene glass research and marked a paradigm shift of MXenes from traditional crystalline 2D materials to 2D amorphous glassy materials.

In this work, we constructed a $Ti_3C_2$-MXene glass ($Ti_3C_2$ glass) model using *ab initio* molecular dynamics simulations and carried out an in-depth study of its glass transition mechanism and intrinsic physical properties. We revealed in detail the structural evolution path of the $Ti_3C_2$ glass during rapid cooling from the liquid state and elucidated the dynamic rearrangement of local atomic configurations in the glass transition process. We also analyzed the atomic structure of the $Ti_3C_2$ glass, including key features such as bond lengths, bond angles, coordination numbers, Voronoi polyhedra, and ring structures, as well as its electronic structure. We further explored the influence of amorphization on the electronic density of states, charge distribution, and local bonding characteristics. These findings not only provide a new platform for understanding the essence of glass but also offer theoretical support for expanding the family of 2D glassy materials.

# Results

**Figure 1a** shows the hexagonal atomic structure model of $Ti_3C_2$-MXene crystal. The hexagonal units are arranged in a periodic and regular manner. After melting at 3000 K (**Figure S1a**), the atoms change from the periodic crystalline arrangement to a disordered distribution. The original [C-$Ti_6$] hexagonal units collapse and form irregular polyhedra such as [C-$C_xTi_x$] and [Ti-$C_xTi_x$], which are randomly distributed in the phase space of the $Ti_3C_2$ melt (**Figure 1b**). Rapid cooling of this melt from 3000 K to 300 K (**Figure S1b**) followed by isothermal relaxation at 300 K (**Figure S1c**) yields $Ti_3C_2$-MXene glass (denoted as $Ti_3C_2$ glass). The atomic arrangement remains disordered, but the polyhedral structures show a tendency to cluster (**Figure 1c**), indicating that the structure recovers some degree of order when going from the highly disordered melt to the glassy state at room temperature.

To understand the dynamic behavior of Ti and C atoms during melting, we calculated their diffusion coefficients at 3000 K (**Figure 1d**). Throughout the melting process, C atoms always diffuse faster than Ti atoms, suggesting that both types of atoms have escaped the constraint of ionic mixed chemical bonds at high temperature. In addition, because C atoms have a lighter molar mass and a smaller atomic radius, they move rapidly within and between the $Ti_3C_2$ layers, whereas Ti atoms, being heavier and larger, diffuse more slowly. The diffusion speeds of both Ti and C reach a peak at approximately 5 ps and then remain stable, consistent with the energy evolution during melting at 3000 K (**Figure S1a**). This indicates complete melting at this point. Ti and C atoms undergo large-scale diffusion within and between the layers, resembling α relaxation, yet the two-dimensional backbone of the melt is preserved. Interestingly, the diffusion coefficient of C atoms first increases, then decreases, and finally rises again during the initial stage of melting. We propose that at the very beginning, C atoms acquire a very high diffusion speed under heating, but their bonding Ti atoms diffuse slowly and have not yet deviated from their equilibrium positions, thus restricting the motion of C atoms and causing the drop in their diffusion speed. As Ti atoms gradually deviate from equilibrium and their diffusion speed increases, the diffusion speed of C atoms rises again, ultimately leading to complete melting. Summing and averaging the diffusion speeds of Ti and C gives the total diffusion coefficient. This coefficient first increases in the early stage of melting and then oscillates within a small range after about 5 ps, reflecting the transition of $Ti_3C_2$ from a regular crystalline state to a highly disordered melt through rapid atomic diffusion.

We calculated the structure factors of crystalline, molten, and glassy $Ti_3C_2$ (**Figure 1e**) to elucidate the structural features during the melting-annealing process. The structure factor of crystalline $Ti_3C_2$ exhibits periodically distributed sharp peaks, with a narrow and high first peak, indicating long-range order. In contrast, the first peak of the structure factors for the melt and the glass shifts to lower Q, broadens, and decreases in intensity. The peak intensity gradually diminishes with increasing distance and eventually normalizes to near 1, suggesting an increase in average interatomic distance and a structure characterized by short-range order and long-range disorder. Notably, the second peak of the structure factors for both the melt and the glass splits at about 6.2 Å, producing a small shoulder that implies the presence of polyhedral networks and ring structures.

We further computed the radial distribution functions (RDF) to gain deeper insight into the structural characteristics of the three states (**Figure 1f**). The RDF of crystalline $Ti_3C_2$ shows periodic sharp peaks, whereas those of the melt and glass display diffuse broad peaks. Interestingly, the RDF peaks of the melt are broader and more diffuse than those of the glass, indicating that the structure recovers some short-range order during the transition from melt to glass. To identify the origin of this short-range order, we projected the contributions of Ti-Ti, Ti-C, and C-C pairs to the RDF (**Figure S2**). The small peak near 1.8 Å arises from C-C contributions, indicating the formation of C chains or C clusters. The strongest peak near 2.2 Å originates from Ti-C contributions, demonstrating that abundant Ti-C interactions still serve as the backbone of the glass network. The peak near 3 Å comes from Ti-Ti contributions, suggesting the presence of [Ti-$Ti_x$] clusters formed by Ti aggregation.

The glass transition temperature ($T_g$) is a crucial parameter for any glassy material. We captured the $T_g$ of $Ti_3C_2$ glass by two independent methods. As shown in **Figure S1b**, during cooling from 3000 K to 300 K the slope of the energy curve changes near 1650 K, indicating a glass transition during rapid cooling. Because Ti-C interactions dominate in $Ti_3C_2$, we examined the Ti-C RDF at different stages of cooling and used the ratio of the valley value ($g_{\min}$) to the peak value ($g_{\max}$) of the first RDF peak (denoted as the $R$ constant) as a function of cooling time to further investigate why $T_g$ occurs near 1650 K (**Figure 1g**). The $R$ constant is defined as [18]

$$R=\frac{g_{\min}}{g_{\max}} \tag{1}$$

Before cooling to 1650 K, the $R$ constant data points are widely scattered. After passing 1650 K, the points gradually converge and become narrowly distributed near 300 K. This change reflects the transition of Ti-C interactions from large-scale $\alpha$ relaxation to local $\beta$ relaxation. The slope of the $R$ constant also changes near 1650 K, further confirming that this temperature is the $T_g$ of $Ti_3C_2$ glass.

The structure factor analysis showed that the average interatomic distance changes significantly from the crystal to the melt and then to the glass. We examined the densities and occupied volumes of Ti and C atoms (**Figure 1h**) to reveal the effect of this change. Crystalline $Ti_3C_2$ has the highest atomic density because the atoms are periodically and tightly arranged on lattice points. After melting at 3000 K, the highly symmetric regular arrangement is destroyed, the atoms become disordered, and the originally compact six-coordinate structure evolves into a variety of coordination environments, leading to a lower atomic occupancy in the same volume and thus a reduced density. Upon rapid cooling to the glass, atomic coordination reorganizes, many optimal coordination configurations appear, and some order is restored. Consequently, the atomic density of the glass lies between that of the crystal and that of the melt. The occupied volume follows a similar trend. The volume of the glass is intermediate between those of the crystal and the melt, indicating that atomic interactions in the glass are more compact than in the melt, forming partial short-range order, while the overall structure remains long-range disordered and cannot achieve the highly symmetric periodic close packing of six-coordinate sites found in the crystal.

We computed the system energies of crystalline, molten, and glassy $Ti_3C_2$ (**Figure**

**1i**). The crystal has the most negative energy and is thermodynamically most stable. The melt has the highest energy and is unstable. The glass has an intermediate energy and is in a metastable thermodynamic state, consistent with the energy behavior of traditional glassy materials.

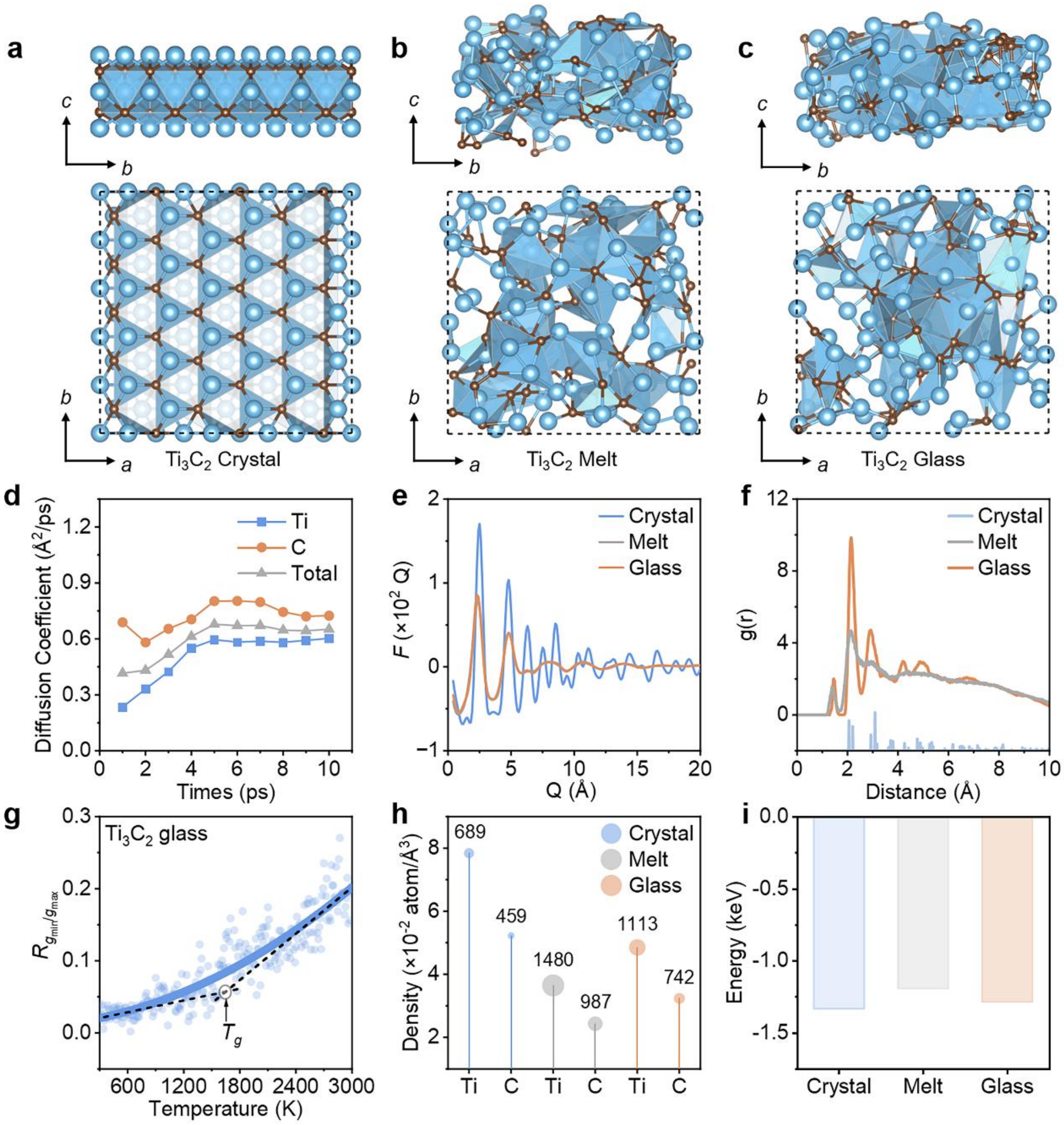

**Fig. 1 | Glass transition mechanism of $Ti_3C_2$-MXene.** (a) Crystal structure of $Ti_3C_2$-MXene. (b) Melt structure of $Ti_3C_2$-MXene. (c) Glass structure of $Ti_3C_2$-MXene. (d) Diffusion coefficients of Ti atoms, C atoms and their average during melting. (e) Structure factors of the crystal, melt and glass. (f) Radial distribution functions of the crystal, melt and glass. (g) Glass transition temperature of $Ti_3C_2$-MXene. (h) Density and volume of Ti and C atoms in the crystal, melt and glass. The unit of volume is $Å^3$. (i) System energies of the crystal, melt and glass.

To better understand the relaxation behavior around the glass transition, we extracted atomic configurations at five temperatures during cooling (1250 K, 1450 K, 1650 K, 1850 K, and 2050 K) and performed *ab initio* molecular dynamics simulations of isothermal relaxation at each of these temperatures. Using the atomic trajectories, we calculated the mean square displacement (MSD) to evaluate the relaxation mechanism near $T_g$ (**Figure 2a**). The MSD is given by

$$\text{MSD}=\frac{1}{N}\sum_{i=1}^{N}\left[(dx_i)^2+(dy_i)^2+(dz_i)^2\right] \tag{2}$$

where $N$ is the number of atoms and $dx_i$, $dy_i$, $dz_i$ are the positional changes of atom i over a given time interval. Taking $T_g$ (1650 K) as a boundary, the MSD above $T_g$ continuously increases with simulation time, whereas at and below $T_g$ the MSD first increases rapidly and then fluctuates within a small range. This indicates that atomic motion above $T_g$ is dominated by α relaxation, and upon reaching $T_g$ and further cooling, the relaxation behavior changes from $\alpha$ to $\beta$ relaxation. This not only confirms the reliability of the $T_g$ values obtained from energy evolution and the $R$ constant, but also shows that $Ti_3C_2$ glass shares a similar transition mechanism with conventional glasses, namely a change from $\alpha$ to $\beta$ relaxation near $T_g$.

To further understand the atomic motion mechanism of $Ti_3C_2$-MXene before and after the glass transition, we projected the trajectories of Ti and C atoms from the atomic structure models relaxed at five temperatures (1250 K, 1450 K, 1650 K, 1850 K and 2050 K) onto the XY plane (**Figure S3**). The results show that above $T_g$, the atoms exhibit large-scale diffusive motion in the XY plane, whereas at and below $T_g$, the atomic motion is confined to small local regions. Considering that $Ti_3C_2$-MXene has a thickness of several atomic layers, we further plotted the three-dimensional projections of the atomic trajectories at the same five temperatures in the space spanned by the X, Y and Z directions (**Figure 2b-f**). It can be seen that Ti and C atoms not only diffuse in the XY plane but also undergo small movements in the Z direction, while the overall two-dimensional structure of the system is maintained. The XYZ projections also clearly demonstrate that above $T_g$ the motion corresponds to $\alpha$ relaxation with large-scale diffusion, and at and below $T_g$ the motion corresponds to $\beta$ relaxation with small-scale local motion.

Interestingly, even above $T_g$, the diffusive motion of $Ti_3C_2$ atoms is confined to a limited region of phase space and does not become global. As a result, the overall structure is disorderly dispersed in discrete partitions of phase space. This indicates that the glass transition of $Ti_3C_2$ exhibits a clear ergodicity breaking phenomenon.

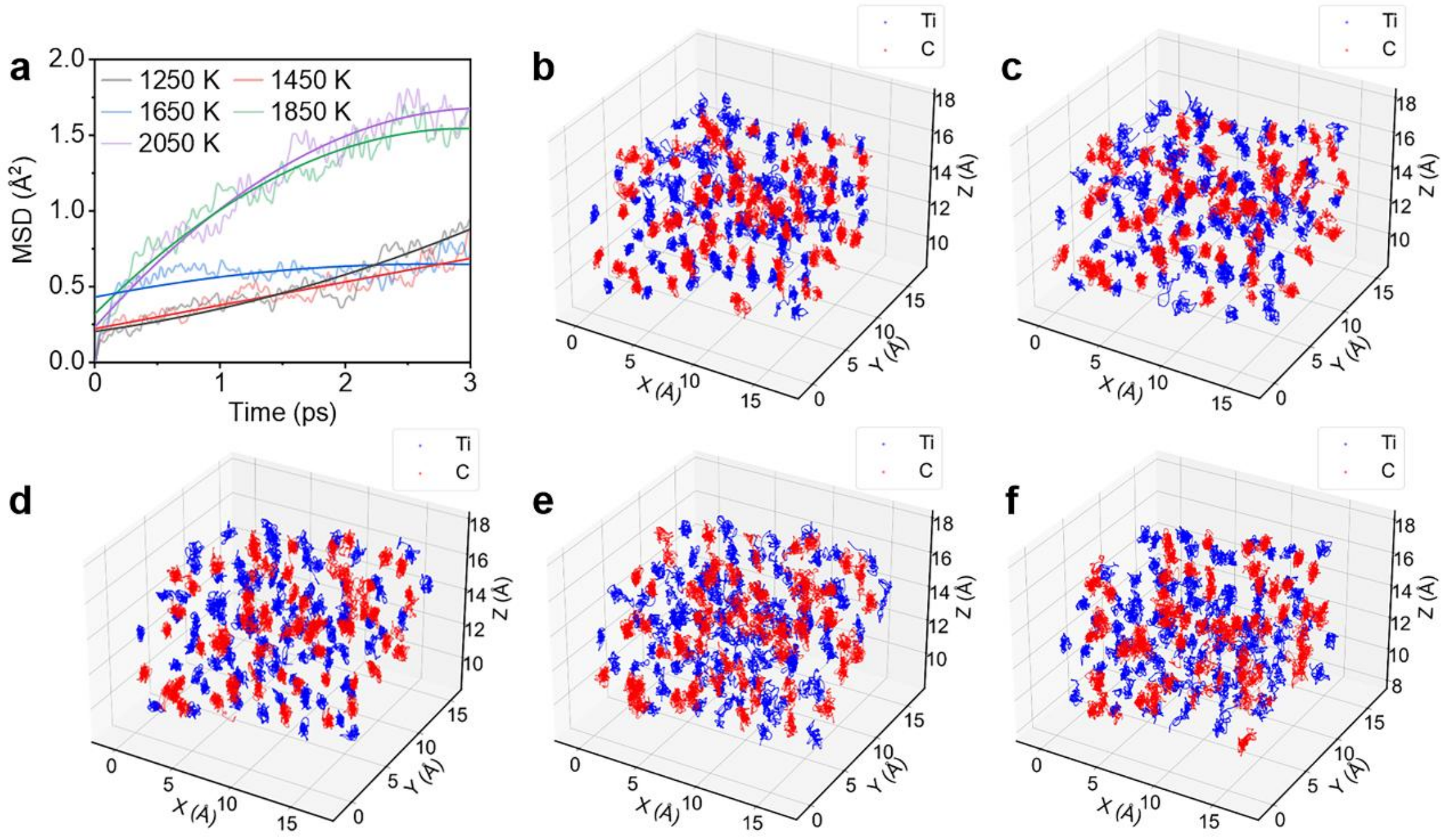

**Fig. 2 | Mean square displacement and trajectory projections of Ti and C atoms during isothermal relaxation of $Ti_3C_2$-MXene melt annealed to different temperatures.** (a) Mean square displacement (The smooth solid line represents the average value of the mean square displacement curve). Projections of atomic relaxation

trajectories in the space spanned by the X, Y and Z directions, (b) 1250 K. (c) 1450 K. (d) 1650 K. (e) 1850 K. (f) 2050 K.

The above observations indicate that $Ti_3C_2$ glass possesses an intriguing combination of long-range disorder and short-range order. We analyzed this short-range order in detail. **Figure S4a** shows the distribution of bond lengths in $Ti_3C_2$ glass. The glass not only retains the intrinsic Ti-C bonds but also exhibits new C-C and Ti-Ti bonds (**Figure 3a**). This is an important finding. $Ti_3C_2$ glass is a completely new glass structure that integrates ionic, covalent, and metallic bonds, thus combining the bonding characteristics of various glass types. The bond lengths of Ti-C, C-C, and Ti-Ti all follow normal distributions, evidencing short-range order. **Figure S4b** displays the major bond angle distributions. The Ti-C-Ti and C-Ti-C angles also approximately follow normal distributions, further confirming short-range order (**Figure 3b**). In addition, the appearance of new bonds brings about bond angles such as Ti-Ti-Ti, Ti-Ti-C, Ti-C-C, and C-C-C (**Figure 3c-f**). Although these angles do not show normal distributions, they are concentrated in specific angle ranges, again reflecting short-range order. Notably, the presence of the C-C-C angle suggests the formation of C chains in the glass, which may act as a load-bearing backbone and endow $Ti_3C_2$ glass with exceptionally high mechanical performance.

To understand why short-range order occurs in specific bond-length and bond-angle ranges, we compared the bond-length distributions (**Figure 3a**) and bond-angle distributions (**Figure 3b**) of $Ti_3C_2$ glass and crystal. The dominant Ti-C bond lengths in the glass lie in the range of 2.0–2.3 Å, which is identical to the distribution range of Ti-C bonds in the crystal. Similarly, the Ti-C-Ti and C-Ti-C bond angles in the glass are mainly distributed in 80–90 ° and 90–100 °, respectively, also matching the crystal. This indicates that the short-range order in the glass arises from a tendency of $Ti_3C_2$ to revert toward its crystalline structure during annealing, causing the concentrated distributions of some bond lengths and angles to coincide with those of the crystal.

The aforementioned reorganization of coordination environments leads to a diversity of coordination and changes in atomic density and occupied volume. We further investigated the coordination number distribution in $Ti_3C_2$ glass (**Figure 3g**). Coordination numbers range from 1 to 8, confirming the existence of coordination reorganization and multiple coordination states. Statistical analysis of the coordination number distribution (**Figure 3h**) shows that the coordination numbers follow a normal distribution, indicating that the coordination also exhibits short-range order. **Figures 3i and 3j** show the coordination in crystalline $Ti_3C_2$. Ti atoms on the surface are three-coordinated, while Ti and C atoms in the interior are six-coordinated. In comparison, the glass contains a large number of three- and six-coordinated sites, but also many four-coordinated sites. We speculate that this arises because both Ti and C have four valence electrons, and forming four-coordinated structures is favorable for constructing a stable glass network. Moreover, the presence of seven- and eight-coordinated sites indicates the existence of overcoordinated atomic clusters, which can significantly enhance the mechanical properties of the glass.

Projecting the coordination number contributions onto Ti and C atoms separately (**Figure S5**) reveals that the coordination structures of both elements follow normal distributions, implying that both contribute importantly to the short-range order. The coordination numbers of Ti are mainly in the range of 1–6, whereas those of C are mainly in the range of 4–8, indicating that the overcoordinated clusters are primarily nucleated by C atoms.

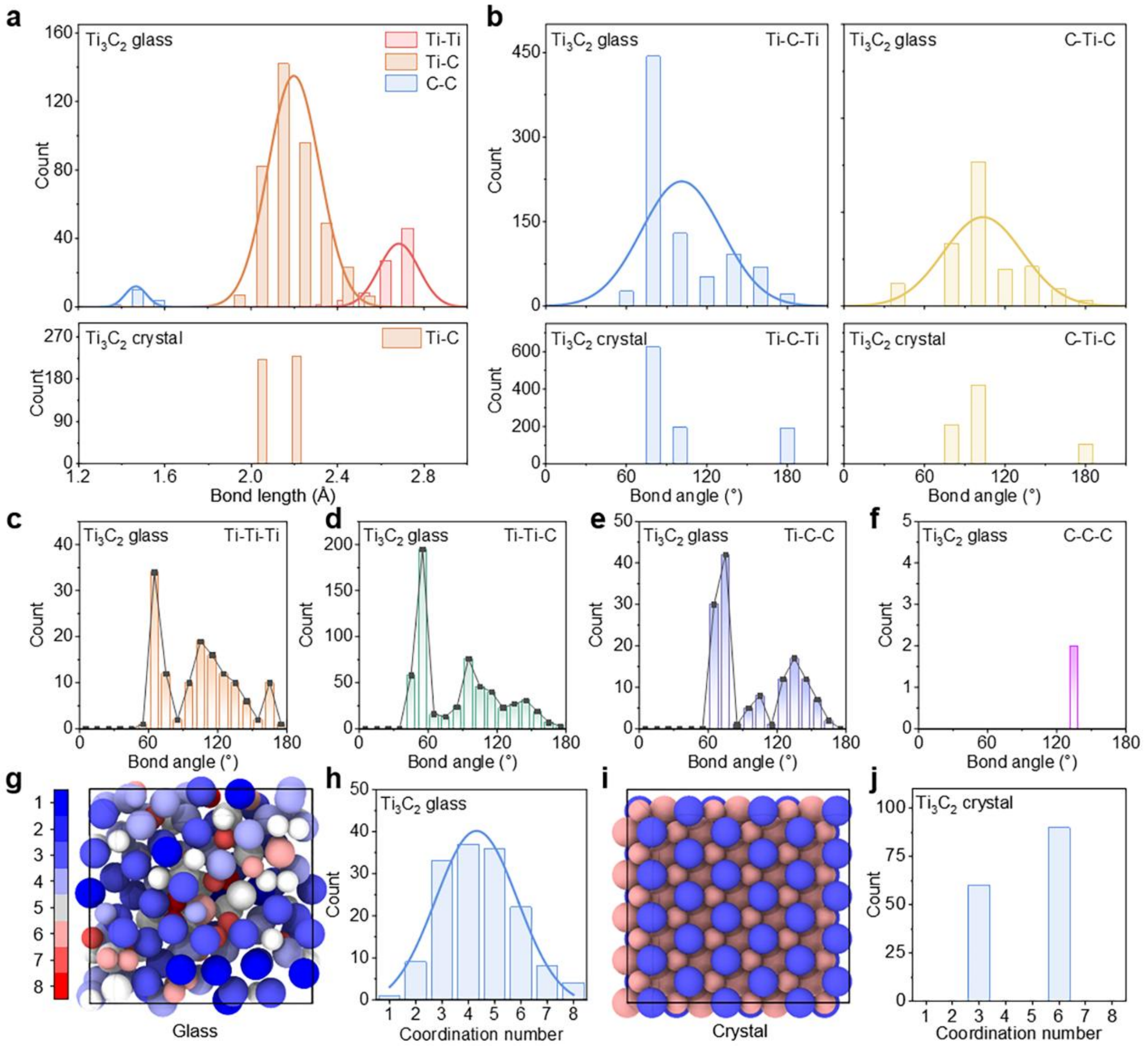

**Fig. 3 | Short-range structures of $Ti_3C_2$-MXene glass and crystal.** (a) Bond length distributions of the glass and the crystal. (b) Bond angle distributions present in both the glass and the crystal (Ti-C-Ti and C-Ti-C angles). (c) Ti-Ti-Ti bond angle distribution in the glass. (d) Ti-Ti-C bond angle distribution in the glass. (e) Ti-C-C bond angle distribution in the glass. (f) C-C-C bond angle distribution in the glass. (g) Atomic coordination structure of the glass. (h) Distribution of coordination numbers in the glass. (i) Atomic coordination structure of the crystal. (j) Distribution of coordination numbers in the crystal.

Having studied the contribution of short-range structure to short-range order from the perspectives of chemical bonds and coordination numbers, we next examined the Voronoi polyhedra as a topological descriptor. **Figure 4a** shows the two-dimensional view of Voronoi polyhedra in $Ti_3C_2$ glass. Overall, the glass consists of various irregular polyhedra and exhibits topological disorder. Interestingly, statistical analysis of the Voronoi indices (**Figure 4b**) still reveals some order. Polyhedra centered on Ti atoms are dominated by three- and four-faced polyhedra, whereas those centered on C atoms are dominated by five- and six-faced ones. This pattern is consistent with the coordination number trends mentioned above, i.e., Ti atoms have low coordination numbers and C atoms have high coordination numbers.

**Figure 4c** visualizes six representative Voronoi polyhedra. The C-centered polyhedron with index <0,0,5,2,0,0> and the Ti-centered polyhedron with index <0,0,5,1,1,0> both contain five pentagonal faces (accounting for 71.4% of all faces), indicating strong topological disorder. The C-centered polyhedron with index <0,1,3,2,1,0> contains quadrilateral, pentagonal, hexagonal, and heptagonal faces, with pentagons being the most abundant. This diversity makes it a backbone structure in the glass network. The C-centered polyhedron with index <0,1,4,1,0,0> has four pentagonal faces, approaching an icosahedral state, which creates a geometric frustration effect that forces atoms to remain disordered over long distances. The Ti-centered polyhedron with index <0,1,1,1,1,0> exhibits a balanced distribution of quadrilateral, pentagonal, hexagonal, and heptagonal faces. Its highly distorted geometry breaks the crystallization tendency of Ti and hinders local ordering. The C-centered polyhedron with index <0,1,2,1,1,0> contains 40% pentagons that cooperate with quadrilaterals, hexagons, and heptagons, favoring the formation of shear-resistant units that resist deformation-induced crystallization.

Given the rich variety of Voronoi polyhedra in $Ti_3C_2$ glass, we studied the distribution of the number of faces per polyhedron to further understand the fundamental topological characteristics (**Figure S6**). The number of faces ranges from 3 to 8, with five-faced and six-faced polyhedra being the most abundant. The appearance of odd numbers of faces indicates that the symmetry of the topological structure is broken during the evolution from crystalline to glassy state. The widespread presence of five-faced polyhedra suggests that $Ti_3C_2$ has a strong glass-forming ability and can easily break the symmetry of the crystalline state. Interestingly, the widespread presence of six-faced polyhedra indicates a tendency for local crystallization during the glass relaxation process. Moreover, the face number distribution follows a normal distribution, again illustrating the phenomenon of order within disorder in $Ti_3C_2$ glass.

To evaluate the glass-forming ability of $Ti_3C_2$, we further compared the distribution of polygonal faces that constitute the Voronoi polyhedra, focusing on pentagons and hexagons because they are directly related to glass formation and devitrification (**Figure 4d**). For Ti-centered polyhedra, the number of pentagons is slightly higher than the number of hexagons. For C-centered polyhedra, the number of pentagons is slightly lower than the number of hexagons. The ratio of pentagons to hexagons is above 1 for Ti-centered polyhedra and below 1 for C-centered polyhedra. A ratio above 1 generally favors glass formation, whereas a ratio below 1 favors crystallization. This indicates that the strong glass-forming ability of $Ti_3C_2$ originates mainly from Ti atoms, while the local crystallization tendency arises mainly from C atoms. We speculate that this is related to the strong covalency of C atoms.

We further calculated the sphericity distribution of local atomic structures in $Ti_3C_2$ glass to study their symmetry. A sphericity close to 1 indicates high symmetry, whereas a value far from 1 indicates low symmetry. As shown in **Figure 4e**, the most frequent sphericity range for both Ti-centered and C-centered local structures is 0.8 to 0.9. This indicates that many polyhedra deviate from the highly symmetric structure of the original crystal, but the deviation from 1 is not large due to partial crystallization during relaxation. At the same time, there are many local structures with sphericity ranging from 0 to 0.8, indicating highly distorted local atomic configurations. This not only highlights that the glass transition severely breaks the symmetry of local atomic structures but also demonstrates the strong glass-forming ability of $Ti_3C_2$.

The above analysis of the atomic structure of $Ti_3C_2$ glass reveals that the glass is mainly composed of atomic clusters of different types, different compositions, and different degrees of distortion. Based on the spatial distribution of these clusters, we constructed a phase diagram of $Ti_3C_2$ glass (**Figure 4f**) to better understand its atomic structure. The results show that the main body of $Ti_3C_2$ glass consists of [Ti-$Ti_xC_x$] clusters, within which [Ti-$Ti_x$] clusters and carbon chains are distributed. Therefore, the structure of $Ti_3C_2$ glass can be summarized as a glass network formed by the entanglement of numerous distorted polyhedral clusters such as [Ti-$C_xTi_x$] and [Ti-$Ti_x$] with carbon chains. Notably, local crystallization regions exist in the glass, giving rise to TiC nuclei. We speculate that this is because both Ti and C atoms have four valence electrons, which favors the formation of four-coordinated structures.

The preceding analysis focused on short-range structures in $Ti_3C_2$ glass to explain the short-range order embedded in its long-range disorder. We now extend the discussion to medium-range structures, namely the ring structures that constitute the glass network. **Figure 4g** shows the ring size distribution in $Ti_3C_2$ glass. The rings range from 4-membered to 18-membered, with the 17-membered ring absent. Four-membered rings are the most abundant, which may be attributed to the covalency of C atoms. In addition, the presence of a large number of odd-membered rings deviates significantly from the even-membered ring dominance in crystalline $Ti_3C_2$, indicating that symmetry is broken during vitrification and these distorted odd-membered rings form the glass network. Interestingly, the presence of large multi-membered rings may cause the glass to become brittle.

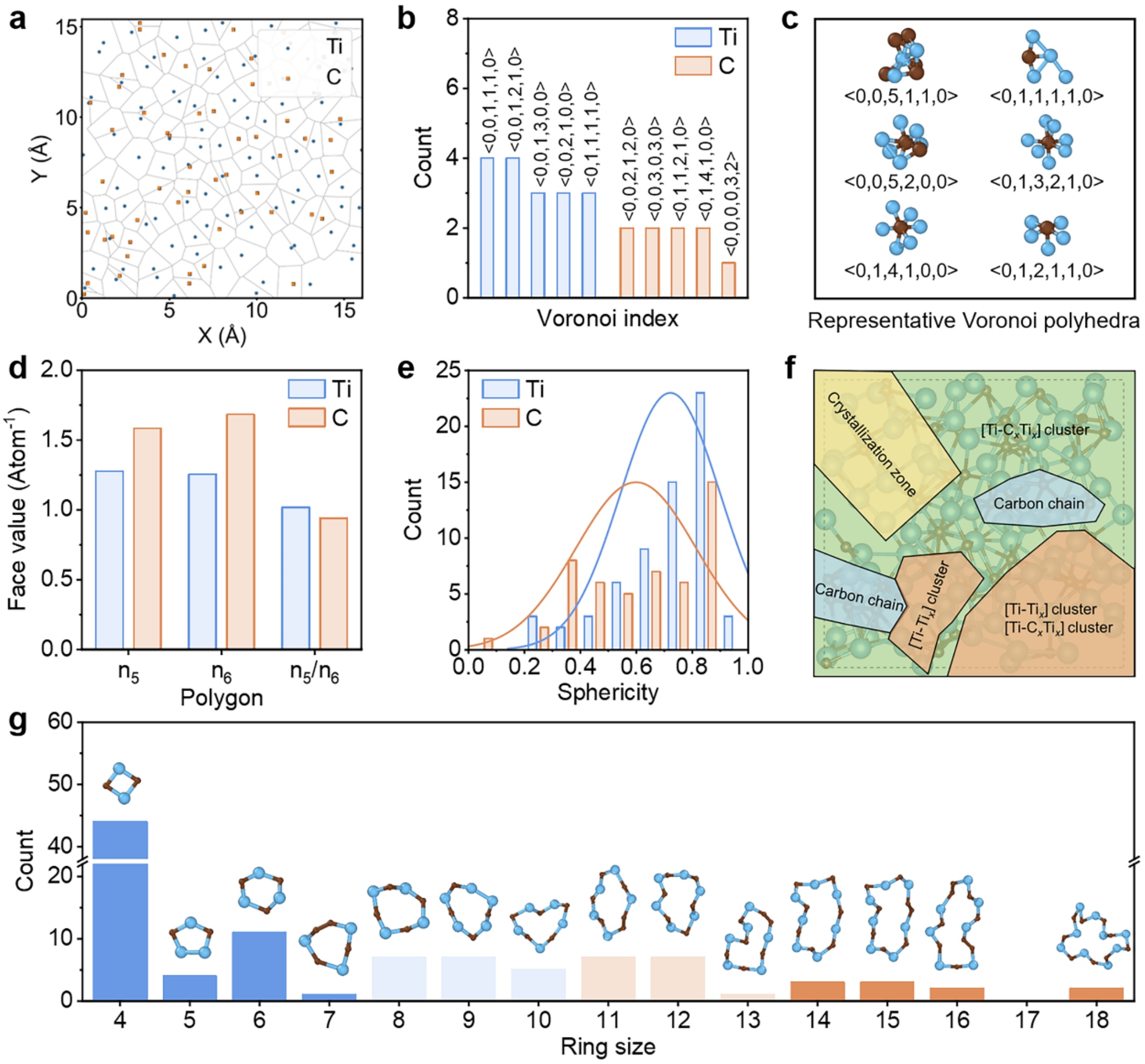

**Fig. 4 | Topological polyhedra and medium-range structures of $Ti_3C_2$-MXene glass.** (a) Voronoi polyhedra distribution. (b) Voronoi index distribution. (c) Representative Voronoi polyhedra. (d) Count and ratio of pentagons and hexagons. (e) Sphericity distribution of the polyhedra. (f) Phase diagram based on the distribution of different types of clusters in $Ti_3C_2$-MXene glass. (g) Ring statistics.

We have explored the fundamental characteristics of $Ti_3C_2$ glass from multiple perspectives, revealing its short-range order and long-range disorder and analyzing its atomic structure in depth. $Ti_3C_2$ glass is an intriguing system that exhibits properties of several different types of glassy materials. This prompts the question whether a thorough investigation of its electronic structure could provide an ideal platform for deciphering the essence of glass. Therefore, we further studied the electronic structure of $Ti_3C_2$ glass.

The calculated electronic density of states (DOS) of crystalline and glassy $Ti_3C_2$ is shown in **Figure S7**. Both exhibit metallic conductivity because there is electronic state density at the Fermi level, and the states near the Fermi level are mainly contributed by Ti atoms. Further analysis reveals that crystalline $Ti_3C_2$ is a two-dimensional material with atomic structure confined to a plane, leading to Anderson localization of electronic states. Electrons are confined to a region, resulting in sharp localized peaks in the DOS (**Figure 5a**). Traditional glassy materials such as $SiO_2$ also exhibit Anderson localization because the long-range disorder of atomic arrangement confines electron motion to local regions. $Ti_3C_2$ glass retains a two-dimensional backbone while its atomic arrangement evolves from periodic to disordered, further strengthening Anderson localization. This strong Anderson localization leads to the appearance of Anderson localized tail states. In $Ti_3C_2$ glass, these tail states overlap due to the tailing effect, resulting in a diffuse localized peak phenomenon in the DOS (**Figure 5b**).

The calculation of the localization index further reveals the Anderson localization of electronic states in $Ti_3C_2$ glass. In crystalline $Ti_3C_2$, the localization index shows a peak at 0 eV (the Fermi level) (**Figure 5c**), corresponding to the localized peak at the Fermi level and indicating that the two-dimensional confinement of the crystal induces Anderson localization. In $Ti_3C_2$ glass, the localization index has large values at deep energy levels but shows a smooth transition near the Fermi level (**Figure 5d**). This further demonstrates that the overlap of strong Anderson localized tail states near the Fermi level gives rise to the diffuse localized peaks in the DOS of the glass.

The earlier bond length and coordination number analyses showed the presence of Ti-Ti and C-C interactions in $Ti_3C_2$ glass. We calculated the bond orders to evaluate the strength and distribution of these interactions. In crystalline $Ti_3C_2$, Ti-C interactions dominate, accompanied by weak Ti-Ti interactions (**Figure 5e**). In $Ti_3C_2$ glass, strong C-C interactions appear with bond orders higher than those of Ti-C and Ti-Ti interactions. Moreover, compared with the crystal, the interactions in the glass are discretely distributed, indicating that vitrification makes the interatomic interactions disordered along with the long-range disorder of atomic arrangement. Nevertheless, Ti-C interactions remain dominant. This shows that the two-dimensional backbone of $Ti_3C_2$ glass is mainly formed by a network of Ti-C bonds, with C chains and Ti clusters embedded within it, together constituting the glass (**Figure 5f**). The bond order results also show that the bond orders of C-C, Ti-C, and Ti-Ti interactions decrease in that order, meaning that C-C interactions are the strongest, Ti-C interactions are intermediate, and Ti-Ti interactions are the weakest. This naturally raises the question whether the chemical bond types in $Ti_3C_2$ glass are a combination of C-C covalent bonds, Ti-C ionic bonds, and Ti-Ti metallic bonds.

We further calculated the electron localization function to reveal the chemical bond types in $Ti_3C_2$ glass. In crystalline $Ti_3C_2$, Ti and C atoms are mainly bonded through ionic interactions, with charge predominantly localized on C atoms. Thus, the positions of C atoms appear red, while Ti atoms lose a large amount of charge and appear blue (delocalized) (**Figure 5g**). In $Ti_3C_2$ glass, the charge redistributes significantly and no longer shows the periodic charge distribution seen in the crystal.

From Ti to C, the color evolves from blue (charge delocalization) to green (intermediate) and then to red (charge localization) (**Figure 5h**), indicating that the ionic interaction between Ti and C atoms is weakened in the glass.

We further visualized the charge distribution on the atomic structure of $Ti_3C_2$ glass to clarify the bonding relationships between atoms (**Figure S8**). In crystalline $Ti_3C_2$, C atoms take a large number of valence electrons from Ti atoms, but Ti atoms still retain a small amount of electrons, indicating that Ti-C interactions are mainly ionic. In $Ti_3C_2$ glass, the electron exchange between Ti and C becomes more complex. In some regions, Ti atoms still retain many valence electrons, while in other regions they lose many valence electrons. This is consistent with the bond order calculation, which shows that Ti-C interactions in the glass have a discrete distribution with varying strengths. In addition, a large accumulation of charge between C atoms leads to the formation of covalently bonded C chains. Between Ti atoms, the appearance of [Ti-$Ti_x$] clusters gives rise to metallic bonding. These results indicate that $Ti_3C_2$ glass contains a complex mixture of ionic, covalent, and metallic interactions. This is a very interesting phenomenon discovered in this new type of two-dimensional glassy material, making it a key platform for understanding the essence of glass.

We calculated the effective charge to evaluate the charge transfer between atoms in $Ti_3C_2$ glass. First, we calculated the effective charges of Ti and C atoms in crystalline $Ti_3C_2$ (**Figure 5i**). The average effective charge of C atoms is 4.72 e, and that of Ti atoms is 3.52 e. This fully demonstrates that C atoms take electrons from Ti atoms to form ionic interactions. The distribution of effective charges in the crystal (**Figure 5j**) shows that due to the periodic arrangement of atoms, the effective charge is concentrated at a few specific values. In $Ti_3C_2$ glass, the effective charges of both Ti and C show discrete distributions, indicating the long-range disorder of the glass (**Figure 5k**). Interestingly, the distribution of C atoms is less dispersed, while that of Ti atoms is more dispersed. This may be because Ti is a transition metal with a tunable valence state, so the amount of charge transfer when bonding with C or Ti varies widely. This is consistent with the broad distribution of Ti-C and Ti-Ti bond orders. Meanwhile, the average effective charge of C atoms is 4.70 e and that of Ti atoms is 3.53 e, indicating that the overall charge transfer does not change significantly upon vitrification. Further statistical analysis of the effective charge distributions in $Ti_3C_2$ glass (**Figure 5l**) shows that the effective charge of C atoms is scattered around the specific values found in the crystal and follows a normal distribution. For Ti atoms, although the distribution is also scattered around the specific crystal values, the tunable valence state of Ti leads to an approximately normal distribution pattern.

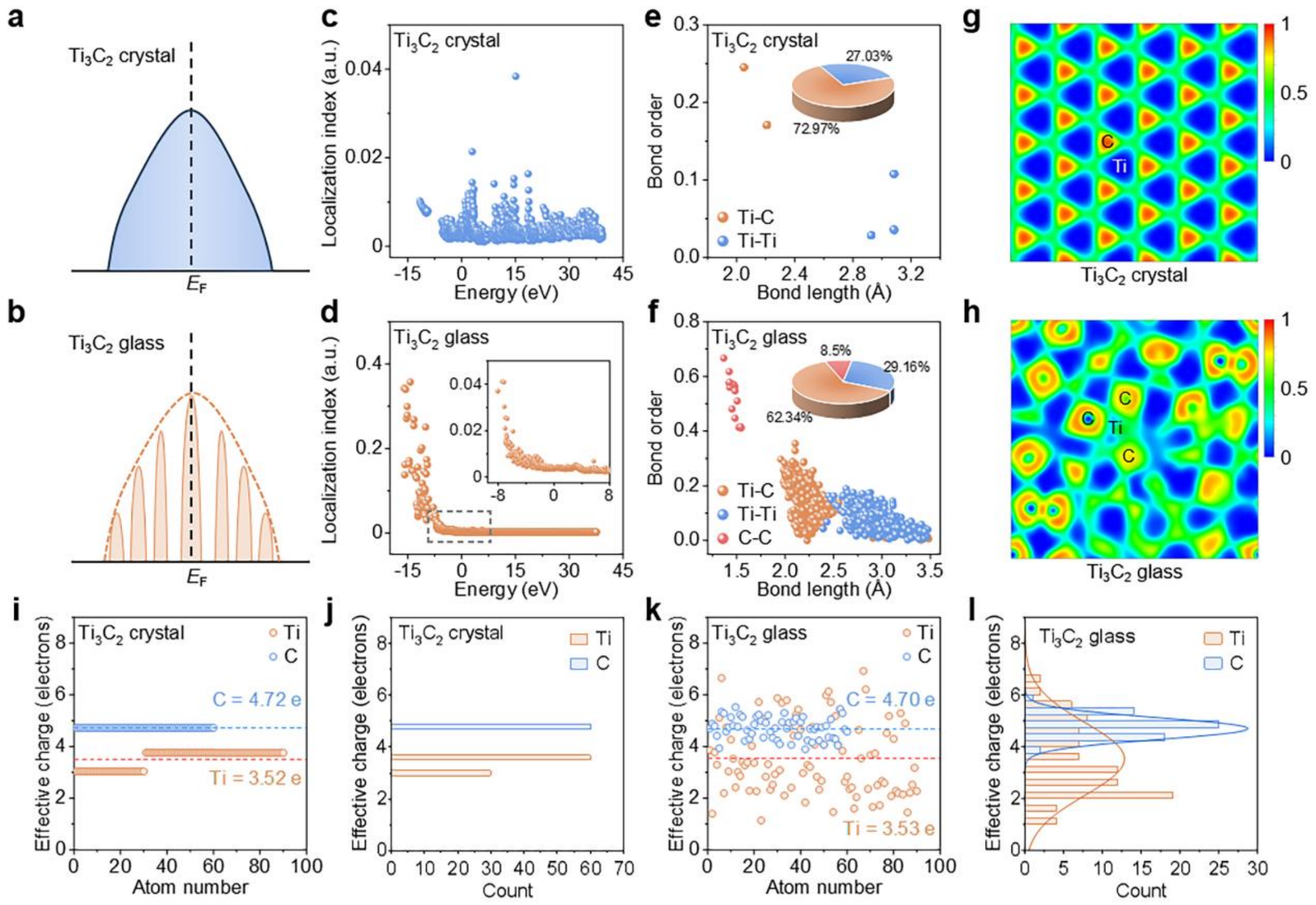

**Fig. 5 | Electronic structures of $Ti_3C_2$-MXene crystal and glass.** (a) Schematic density of states of the crystal. (b) Schematic density of states of the glass. (c) Localization index of the crystal. (d) Localization index of the glass. (e) Bond order of the crystal. (f) Bond order of the glass. (g) Electron localization function of the crystal. (h) Electron localization function of the glass. (i) Effective charge of the crystal. (j) Distribution of effective charge in the crystal. (k) Effective charge of the glass. (l) Distribution of effective charge in the glass.

## Discussion

In summary, we have successfully constructed a model of a novel carbide glass material, $Ti_3C_2$-MXene glass ($Ti_3C_2$ glass), through *ab initio* molecular dynamics (AIMD) simulations of melt quenching. The results show that $Ti_3C_2$-MXene has a well-defined glass transition temperature ($T_g$ = 1650 K). Its glassy state retains a two-dimensional structure, and the constituent atoms exhibit $\alpha$ relaxation above $T_g$ and $\beta$ relaxation below $T_g$. Local atomic structure analysis reveals that numerous distorted polyhedral clusters such as [C-$C_xTi_x$] and [Ti-$C_xTi_x$] dispersed in phase space are entangled with C chains, together forming the two-dimensional network of $Ti_3C_2$ glass.

Electronic structure calculations indicate that $Ti_3C_2$ glass remains metallic due to the appearance of Ti clusters in the glass structure and the overlap of strong Anderson localized tail states. Notably, $Ti_3C_2$ glass displays a mixed ionic-covalent-metallic interaction mode, a phenomenon rarely observed simultaneously in other conventional glass materials. This strongly suggests that $Ti_3C_2$ glass may serve as an ideal platform for unraveling the essence of glass. Our work extends the exploration of two-dimensional glassy materials to the carbide system, paving the way for understanding the nature of glass and designing new functional two-dimensional glasses.

# Methods

## First-principles calculations

The calculations were implemented using Vienna *ab initio* simulation package (VASP) based on density functional theory (DFT) [19,20]. The projector augmented wave (PAW) method [21] was used to describe the electronic-ion interaction, and generalized gradient approximation (GGA) [22] of Perdew-Burke-Ernzerhof (PBE) was used to scheme the electron exchange-correlation functional [21]. The DFT-D3 was used to correct interaction of van der Waals (vdW) [23]. The vacuum region was set to exceed 15 Å in order to avoid interaction between the adjacent layers due to periodic boundary conditions. The optimization of the structure and assessment of electronic characteristics were achieved by using a $2 \times 2 \times 1$ and a $5 \times 5 \times 1$ $k$-points mesh in the Brillouin zone (BZ) for the unit cell calculations, respectively, and the cutoff energy was set at 500 eV. The convergence value of energy and force were less than $10^{-5}$ eV and 0.02 eV/Å, respectively.

The orthogonalized linear combination of atomic orbitals (OLCAO) [24] was used to investigate the bond order (BO) values of $Ti_3C_2$-MXene. The bond order (BO) based on the Mulliken population was calculated by following the equation [24,25]:

$$\rho_{\alpha\beta} = \sum_{n,occ} \sum_{i,j} C_{i\alpha}^{*n} C_{j\beta}^{n} S_{i\alpha,j\beta} \tag{3}$$

where the $i$ and $j$ represent the orbital quantum number, n represents the energy band index, the $C_{j\beta}^{n}$ represents the eigenvector coefficient of the wave function, and $S_{i\alpha,j\beta}$ represents the overlap matrix between atoms $\alpha$ and $\beta$.

## *Ab initio* molecular dynamics simulations

*Ab initio* molecular dynamics (AIMD) simulations were performed using the VASP software package. The Brillouin zone was sampled with a $1 \times 1 \times 1$ k-point grid. The energy convergence criterion was set to $10^{-5}$ eV. All simulations were carried out in the NVT ensemble using a Nose-Hoover thermostat to control the temperature, with a time step of 2 fs. Given the relatively large number of atoms in the system, we used a cutoff energy of 300 eV throughout the entire heating process for melting point determination (from 0 K to 3000 K), during the isothermal melting at 3000 K and the subsequent cooling from 3000 K to 300 K for glass construction, as well as during the first 4 ps of isothermal relaxation at 300 K. Thereafter, the cutoff energy was increased to 500 eV, and the simulation continued for another 6 ps at 300 K to complete the entire AIMD simulation process.

## Model constructions

The orthogonal supercell models of $Ti_3C_2$-MXene crystal ($Ti_3C_2$ crystal) with 150 atoms are constructed with lattice constants a = 16.04 Å and b = 15.41 Å after structure optimization, as shown in **Figure S9a**. Subsequently, the melting points of $Ti_3C_2$ crystal are explored based on NVT ensemble under heating conditions by AIMD simulation. As shown in **Figure S10**, the atoms of $Ti_3C_2$-MXene show disordered distribution, when the simulation temperature reaches 3000 K. The curves for temperature and energy dependence are shown in **Figure S11**. The energies of $Ti_3C_2$-MXene increase with increase of simulation temperature, indicating that the thermal energy from increased temperature are injected in $Ti_3C_2$ crystal to drive the melting of $Ti_3C_2$ crystal.

Based on the study of melting points for $Ti_3C_2$ crystal, the AIMD simulation with NVT ensemble in Nose-Hoover thermostat was implemented to construct the models of $Ti_3C_2$-MXene glass ($Ti_3C_2$ glass). The specific process is as follows: (I) The $Ti_3C_2$ crystal was placed at 3000 K with the duration of 10000 fs to obtain fully melted $Ti_3C_2$; (II) The $Ti_3C_2$-MXene melt ($Ti_3C_2$ melt) was quenched with the rate of 0.5 K/fs from 3000 K to 300 K to obtain the glassy structure; (III) The $Ti_3C_2$ glass was relaxed with the duration of 10000 fs to sufficiently release the internal stress at 300 K. The $Ti_3C_2$ glass atomic structure is shown in **Figure S9b**. The atomic structure model are visualized by VESTA and OVITO software.

## References

1. [Anonymous]. A classy material. *Nat. Phys.* **18**, 603 (2022).
2. Sheng, H. W., Luo, W. K., Alamgir, F. M., Bai, J. M. & Ma, E. Atomic packing and short-to-medium-range order in metallic glasses. *Nature* **439**, 419–425 (2006).
3. Wu, S. *et al.* Bulk and transparent supramolecular glass from evaporation-induced noncovalent polymerization of nucleosides. *Mater. HORIZONS* **10**, 5152–5160 (2023).
4. Anderson, P. W. Through the Glass Lightly. *Science* **267**, 1615–1616 (1995).
5. Novikov, V. N. *&* Sokolov, A. P. Poisson’s ratio and the fragility of glass-forming liquids. *Nature* **431**, 961–963 (2004).
6. Wright, A. C. The Great Crystallite Versus Random Network Controversy: A Personal Perspective. *Int. J. Appl. Glas. Sci.* **5**, 31–56 (2014).
7. Martin, J. D., Goettler, S. J., Fossé, N. & Iton, L. Designing intermediate-range order in amorphous materials. *Nature* **419**, 381–384 (2002).
8. Huang, P. Y. *et al.* Imaging Atomic Rearrangements in Two-Dimensional Silica Glass: Watching Silica’s Dance. *Science* **342**, 224–227 (2013).
9. Ravinder, R., Kumar, R., Agarwal, M. & Krishnan, N. M. A. Evidence of a two-dimensional glass transition in graphene: Insights from molecular simulations. *Sci. Rep.* **9**, (2019).
10. Singh, A., Kim, Y., Henry, R., Ade, H. & Mitzi, D. B. Study of Glass Formation and Crystallization Kinetics in a 2D Metal Halide Perovskite Using Ultrafast

Calorimetry. *J. Am. Chem. Soc.* (2023).

11. Li, F. Y. *et al.* Alloying strategy enables record-low melting temperature in 2D metal halide perovskites. *J. Mater. Chem. C* **13**, 23409–23415 (2025).

12. Naguib, M. *et al.* Two-Dimensional Nanocrystals Produced by Exfoliation of Ti3AlC2. *Adv. Mater.* **23**, 4248–4253 (2011).

13. Fashandi, H. *et al.* Synthesis of Ti3AuC2, Ti3Au2C2 and Ti3IrC2 by noble metal substitution reaction in Ti3SiC2 for high-temperature-stable Ohmic contacts to SiC. *Nat. Mater.* **16**, 814–818 (2017).

14. Liang, Q. *et al.* High-Entropy MXene as Bifunctional Mediator toward Advanced Li-S Full Batteries. *ACS Nano* **18**, 2395–2408 (2024).

15. Li, N., Peng, J., Zhang, P. & Yue, Y. Amorphous MXene Opens New Perspectives. *Adv. Mater.* **35**, (2023).

16. Peng, J. *et al.* Amorphization of MXenes: Boosting Electrocatalytic Hydrogen Evolution. *SMALL* **20**, (2024).

17. Gounzari, M., Kotri, A. & Belkassmi, Y. Evidence of a two-dimensional glass transition in Ti3C2 MXene: Insights from molecular simulations. *Mater. Lett.* **352**, (2023).

18. Wendt, H. R. & Abraham, F. F. Empirical Criterion for the Glass Transition Region Based on Monte Carlo Simulations. *Phys. Rev. Lett.* **41**, 1244–1246 (1978).

19. Kresse, G. & Furthmüller, J. Efficiency of ab-initio total energy calculations for metals and semiconductors using a plane-wave basis set. *Comput. Mater. Sci.* **6**, 15–50 (1996).

20. Kresse, G. & Furthmuller, J. Efficient iterative schemes for ab initio total-energy calculations using a plane-wave basis set. *Phys. Rev. B* **54**, 11169–11186 (1996).

21. Kresse, G. & Joubert, D. From ultrasoft pseudopotentials to the projector augmented-wave method. *Phys. Rev. B* **59**, 1758–1775 (1999).

22. Perdew, J. P., Burke, K. & Ernzerhof, M. Generalized gradient approximation made simple. *Phys. Rev. Lett.* **77**, 3865–3868 (1996).

23. Grimme, S., Antony, J., Ehrlich, S. & Krieg, H. A consistent and accurate ab

initio parametrization of density functional dispersion correction (DFT-D) for the 94 elements H-Pu. *J. Chem. Phys.* **132**, (2010).

24. Ching, W. Y. Theoretical Studies of the Electronic Properties of Ceramic Materials. *J. Am. Ceram. Soc.* **73**, 3135–3160 (1990).

25. Mulliken, R. S. Electronic Population Analysis on LCAO–MO Molecular Wave Functions. II. Overlap Populations, Bond Orders, and Covalent Bond Energies. *J. Chem. Phys.* **23**, 1841–1846 (1955).